\documentclass[lettersize,journal]{IEEEtran}

\usepackage[T1]{fontenc}
\usepackage[utf8]{inputenc}
\usepackage{amsmath,amssymb,amsfonts}
\usepackage{array}
\usepackage{xspace}
\usepackage{textcomp}
\usepackage{stfloats}
\usepackage{url}
\usepackage{graphicx}
\usepackage{cite}
\usepackage{booktabs}
\usepackage{xcolor}
\usepackage{siunitx}
\usepackage{algorithm}
\usepackage{algpseudocode}
\usepackage[hidelinks]{hyperref}
\usepackage{cleveref}          %
\usepackage{multirow}

\newif\ifpreprint \preprinttrue
\newcommand{\preprintnotice}{This work has been submitted to the IEEE for possible publication. Copyright may be transferred without notice, after which this version may no longer be accessible.}
\AtBeginDocument{\ifpreprint
  \AddToHookNext{shipout/foreground}{%
    \put(0.5\paperwidth,-0.2in){\makebox[0pt]{\fbox{\parbox{0.86\paperwidth}{\centering\scriptsize\preprintnotice}}}}}%
\fi}

\crefname{figure}{Fig.}{Figs.}
\Crefname{figure}{Fig.}{Figs.}
\crefname{table}{Table}{Tables}
\Crefname{table}{Table}{Tables}
\crefname{section}{Section}{Sections}
\Crefname{section}{Section}{Sections}
\crefname{subsection}{Section}{Sections}
\Crefname{subsection}{Section}{Sections}
\crefname{subsubsection}{Section}{Sections}
\Crefname{subsubsection}{Section}{Sections}
\crefname{equation}{Eq.}{Eqs.}
\Crefname{equation}{Eq.}{Eqs.}
\crefname{algorithm}{Algorithm}{Algorithms}
\Crefname{algorithm}{Algorithm}{Algorithms}

\newif\iffinal
\finaltrue   %

\newcommand{\ci}[2]{[#1; #2]}                 %

\newcommand{\defplain}[2]{%
  \expandafter\newcommand\csname v#1\endcsname{#2}%
  \expandafter\newcommand\csname n#1\endcsname{#2}}
\newcommand{\defnum}[2]{%
  \expandafter\newcommand\csname v#1\endcsname{#2}%
  \expandafter\newcommand\csname n#1\endcsname{\num{#2}}}
\newcommand{\defpct}[2]{%
  \expandafter\newcommand\csname v#1\endcsname{#2}%
  \expandafter\newcommand\csname n#1\endcsname{\SI{#2}{\percent}}}
\newcommand{\defpctci}[4]{%
  \expandafter\newcommand\csname v#1\endcsname{#2}%
  \expandafter\newcommand\csname n#1\endcsname{\SI{#2}{\percent}}%
  \expandafter\newcommand\csname nci#1\endcsname{\SI{#2}{\percent}~\ci{#3}{#4}}}
\newcommand{\defpctrange}[3]{%
  \expandafter\newcommand\csname n#1\endcsname{\SIrange{#2}{#3}{\percent}}}
\newcommand{\defnumrange}[3]{%
  \expandafter\newcommand\csname n#1\endcsname{\numrange{#2}{#3}}}
\newcommand{\defsec}[2]{%
  \expandafter\newcommand\csname n#1\endcsname{\SI{#2}{\second}}}
\newcommand{\defsecrange}[3]{%
  \expandafter\newcommand\csname n#1\endcsname{\SIrange{#2}{#3}{\second}}}

\newcommand{\defrange}[3]{%
  \expandafter\newcommand\csname n#1\endcsname{#2--#3}}   %
\newcommand{\defci}[3]{\expandafter\newcommand\csname n#1\endcsname{\ci{#2}{#3}}}  %
\algrenewcommand\algorithmicrequire{\textbf{Input:}}
\algrenewcommand\algorithmicensure{\textbf{Output:}}

\newcommand{\PO}{P0\xspace}
\newcommand{\Sil}{S\xspace}
\newcommand{\SD}{S+D\xspace}
\newcommand{\Lown}{L-own\xspace}
\newcommand{\Lzero}{L-zero\xspace}
\newcommand{\Lcommon}{L-common\xspace}

\newcommand{\thetadev}{\theta_{\mathrm{dev}}}

\newcommand{\figorph}[4]{%
  \IfFileExists{figures/#1}{\includegraphics[width=#2]{figures/#1}}{%
    \fbox{\parbox[c][#3][c]{\dimexpr#2-2\fboxsep-2\fboxrule}{\centering\textcolor{red}{\textbf{[placeholder: #4]}}}}}}
\newcommand{\nShortGen}{906}                 %
\newcommand{\nShortGenRN}{899}               %
\newcommand{\nFilesBoth}{2,430}              %
\newcommand{\nWindow}{64,600}                %
\newcommand{\nWindowRN}{64,000}
\newcommand{\nThrAasist}{15.2896}\newcommand{\nThrRawnet}{12.6654}
\newcommand{\nThrXlsrAasist}{9.2632}\newcommand{\nThrXlsrSls}{7.9927}
\graphicspath{{figures/}}

\begin{document}

\title{Beyond Silence: How Duration and Input Padding Affect the Evaluation of Spoofing Countermeasures Against Voice Clones}

\author{Jaromir~Tovarek, Pavol~Partila, Michal~Pytlik, Juliana~Mikesova,
        and~Miroslav~Voznak%
\thanks{This work was funded by the European Union under the REFRESH -- Research Excellence For REgion Sustainability and High-tech Industries Project CZ.10.03.01/00/22\_003/0000048 via the Operational Programme Just Transition, and in part by the Ministry of Education, Youth and Sports of the Czech Republic through the Student Grant Competition at V\v{S}B -- Technical University of Ostrava under Project SGS SP2026/004. (Corresponding author: Pavol Partila.)}%
\thanks{The authors are with the Department of Telecommunications, Faculty of Electrical Engineering and Computer Science, V\v{S}B -- Technical University of Ostrava, 17. listopadu 2172/15, 708 00 Ostrava, Czechia (e-mail: pavol.partila@vsb.cz).}}

\markboth{}%
{Tovarek \MakeLowercase{\textit{et al.}}: Duration and Input Padding in Evaluating Spoofing Countermeasures}

\maketitle

\begin{abstract}
A fixed-window detector can apply the same padding rule to genuine and cloned speech yet receive padded inputs from only one class. We examined this effect on an English-language corpus with 20 target speakers and three cloning systems. On the original recordings, the non-speech share of the input window, used alone as a detection score, yielded an equal error rate (EER) of 3.6\,\%, compared with 4.7\,\% for the best of 14 spoofing countermeasures. After we matched the duration of leading and trailing non-speech, \nShortGen{} of 1,000 genuine recordings but none of 1,500 clones required padding. On these same files, mean EER across four ASVspoof 2019 LA models fell from 51.7\,\% with repeat padding to 27.8\,\% with zero padding. In a separate control that also matched file duration, pooled EERs ranged from 40.7\,\% to 48.5\,\% for the eight single-corpus detectors and from 15.9\,\% to 21.2\,\% for the two multi-corpus detectors tested. Pooled performance did not predict acceptance for individual generators: on silence-matched files, the six multi-corpus detectors accepted 67.4--99.4\,\% of clones from one unseen generator at their default threshold. Six speaker verification configurations also accepted most clones at thresholds selected on a separate calibration pool. We recommend reporting padding exposure by class, the EER of the non-speech score under each padding rule, performance after silence and duration matching, and acceptance by generator at the operating threshold.
\end{abstract}


\section{Introduction}
\label{sec:intro}

\IEEEPARstart{C}{ommercial} voice cloning services and open-source zero-shot text-to-speech (TTS) models can imitate a speaker from seconds to minutes of reference audio \cite{elevenlabs,casanova2024xtts,hu2026qwen3tts}. In voice authentication, an automatic speaker verification (ASV) system assesses the claimed identity; a spoofing countermeasure (CM) assesses whether the recording is bona fide or spoofed \cite{wu2015spoofing,kinnunen2020tdcf}. Most published CMs are trained on a single ASVspoof corpus \cite{wang2020asvspoof2019,todisco2019asvspoof,wang2024asvspoof5,wang2026asvspoof5db}. Benchmarks commonly compare them by equal error rate (EER) \cite{dowerah2026arena}.

EER measures how well scores separate the classes, not which properties of a recording a detector uses. Genuine speech and clones collected through different pipelines may differ in the duration of an initial pause, the amount of speech, or the sound recorded before speech begins. ASVspoof 2019 LA models can exploit leading and trailing silence \cite{zhang2021silence,muller2021silence,zhang2023silence,liu2023asvspoof2021}. Interventions on non-speech can reveal this dependence \cite{rubio2026intervention,sahidullah2026shortcut}, and processing the classes differently can introduce new cues \cite{shim2023coinflip,muller2026watermark}. A less obvious case arises when the rule is identical: if only genuine recordings are shorter than the input window, changing the padding changes only genuine inputs.

Our corpus exhibits this mismatch. Genuine recordings typically begin with a reading pause, whereas clones from ElevenLabs, XTTS~v2, and Qwen3-TTS start sooner and contain more than twice as much speech by median duration. On the original recordings, a score based solely on the non-speech share of the input window yields an EER of 3.6\,\%; the best CM achieves 4.7\,\%. This comparison establishes that the cue is available, not that the best detector uses it.

\begin{figure*}[!t]
\centering
\IfFileExists{figures/T_fig0_pipeline.pdf}{%
  \includegraphics[width=\textwidth]{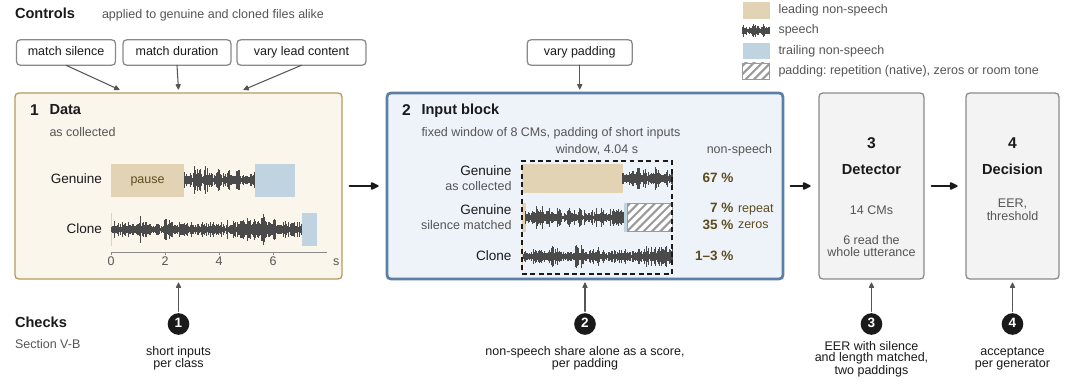}}{%
  \fbox{\parbox[c][2.6in][c]{\dimexpr\textwidth-2\fboxsep-2\fboxrule}{\centering\textcolor{red}{\textbf{[placeholder: figures/T\_fig0\_pipeline.pdf]}}}}}
\caption{From recording to decision. The examples show median durations for the genuine and cloned recordings. Eight CMs use an approximately 4-s input window and pad shorter files; percentages denote the median non-speech share after input processing (\cref{tab:cond}). The other six read the whole utterance. The upper labels identify the interventions. The lower labels identify the four evaluation checks in \cref{sec:checks}.}
\label{fig:overview}
\end{figure*}

We first match leading and trailing non-speech duration across classes. On these files, we vary how short inputs are padded. In a separate condition, we truncate eligible files to a common duration. A further comparison varies the content of the leading segment without changing the speech core (\cref{fig:overview}). The study makes four contributions:

\begin{enumerate}
\item We distinguish silence in the audio file from non-speech in the detector window and measure the latter after input processing. The protocol, per-trial scores, and audio from four consenting speakers are available \cite{partila2026dataset,partila2026clones}.
\item We isolate the effect of padding on the same files. Across four ASVspoof 2019 LA models, mean EER is 51.7\,\% with the repetition used in training and 27.8\,\% with zeros. The clone inputs are unchanged. With file duration also matched, none of the eight single-corpus CMs achieves an EER below 40\,\% for more than one generator.
\item We distinguish score separation from decisions at fixed thresholds. The CMs differ in whether their errors fall mainly on genuine users or on clones. At their respective calibration-pool EER thresholds, all six ASV configurations accept most silence-matched clones from each generator.
\item We propose four checks that distinguish a class cue introduced by input processing from the errors a detector makes at its operating threshold (\cref{sec:checks}).
\end{enumerate}

\section{Related Work}
\label{sec:related}

\subsection{Voice cloning and speaker verification}

Zero-shot TTS can reproduce the voice of a previously unseen speaker without speaker-specific training \cite{casanova2022yourtts,wang2023valle}. XTTS~v2 \cite{casanova2024xtts} and Qwen3-TTS \cite{hu2026qwen3tts} provide open-source implementations; ElevenLabs offers a commercial service \cite{elevenlabs}. Prior work has documented the susceptibility of speaker verification to synthetic speech \cite{wu2015spoofing}, including deployed voice sign-in systems \cite{wenger2021hello} and systems combining ASV with a CM \cite{kassis2023breaking}. Tandem evaluation measures the cost of errors made by the pair \cite{kinnunen2020tdcf,kinnunen2018tdcf}. We use the architecture-agnostic detection cost function (a-DCF) adopted in ASVspoof 5 \cite{shim2024adcf}. Our ASV configurations include GMM-UBM and i-vector/PLDA baselines \cite{reynolds2000gmm,dehak2011ivector}, as well as x-vector and ECAPA-TDNN embeddings trained on VoxCeleb \cite{snyder2018xvector,desplanques2020ecapa,nagrani2017voxceleb}.

\subsection{Countermeasures and benchmarks}

The ASVspoof challenges established widely used protocols for logical-access spoofing \cite{wang2020asvspoof2019,todisco2019asvspoof,liu2023asvspoof2021,nautsch2021asvspoof,yamagishi2021asvspoof}. RawNet2 \cite{tak2021rawnet2}, RawGAT-ST \cite{tak2021rawgat}, and AASIST \cite{jung2022aasist} achieve low EERs on ASVspoof 2019 LA, but benchmark performance need not carry over to recordings collected elsewhere \cite{muller2022generalize}. Self-supervised front ends \cite{tak2022wav2vec,wang2022selfsupervised,zhang2024sls,kulkarni2024generalization} and training on multiple corpora \cite{ge2025antideepfake,huang2025datacentric}, including collections such as MLAAD \cite{muller2024mlaad}, address this problem. A recent survey reviews the use of such foundation models across biometric tasks, including speech anti-spoofing \cite{otroshi2025foundation}. Adding training data does not invariably improve generalization: the choice of front end and classifier also matters \cite{dao2026comparison}. ASVspoof 5 \cite{wang2024asvspoof5,wang2026asvspoof5db,wang2026asvspoof5eval}, built on the English portion of Multilingual LibriSpeech \cite{pratap2020mls}, reduced class differences in peak amplitude, leading and trailing non-speech duration, and utterance duration \cite{wang2026asvspoof5db}.

On VoxENES, which includes Qwen3-TTS, five of eight pretrained detectors had EERs of at least 47\,\% \cite{sharma2026voxenes}. On VIVED, models trained only on ASVspoof 5 performed worse than models trained on VIVED, which increases speaker diversity and applies the same channel processing to both classes \cite{wang2026vived}. Leaderboards such as Speech DF Arena \cite{dowerah2026arena} pool results across corpora. Such rankings do not show how often a particular generator is accepted at a fixed threshold. Cross-language evaluations have examined this distinction by transferring thresholds from external benchmarks \cite{borodin2026travel}.

Input length presents a separate problem. Cropping or extending an utterance can change detection performance; one fixed-length experiment found a higher EER at 2~s than at 4~s \cite{rosello2023conformer}. VoxENES applies the same zero-padding rule to both classes and leaves the effect of padding artifacts open \cite{sharma2026voxenes}. Our question concerns exposure to that rule: what happens when one class routinely requires padding and the other does not?

\subsection{Shortcut learning and non-speech cues}

A classifier can perform well on a benchmark by exploiting a feature whose association with the label does not hold elsewhere \cite{geirhos2020shortcut}. Such artifacts have been documented in ASVspoof 2017 \cite{chettri2020artefacts}. Models trained on ASVspoof 2019 LA can exploit the duration of leading and trailing silence and lose accuracy when it is removed \cite{zhang2021silence,muller2021silence,zhang2023silence,liu2023asvspoof2021}. SASSD addresses sensitivity to silence trimming through augmentation and multitask meta-learning \cite{sassd2024}. Processing only one class can introduce a stronger cue than the one under study: examples include replacing non-speech frames with zeros \cite{shim2023coinflip} and watermarking synthetic speech alone \cite{muller2026watermark}. Sahidullah et al.\ \cite{sahidullah2026shortcut} use interventions and linear mixed models to study such cues, including the proportion of non-speech.

Rubio et al.\ \cite{rubio2026intervention} distinguish traces of synthesis from pipeline properties correlated with the class. Their interventions modify the latter while preserving the former; non-speech was the dominant shortcut in their experiments. Attribution studies also suggest that the relevant signal depends on the classifier: within the training domain, WavLM-based AASIST attended to non-speech and recording environment, whereas a WavLM-based SLS classifier attended to word boundaries \cite{stanek2026hear}.

We examine a stage between the file and the classifier: cropping to the model window and filling any unused samples. Rather than modifying one class, we apply the same controls to both and verify preservation of the speech core in the silence and long-lead comparisons. We then measure the non-speech share in the resulting window and evaluate it as a score without fitting a classifier. This distinction lets us ask separately whether a cue is present and whether changing it affects a model's decisions.

\section{Corpus and Controlled Protocol}
\label{sec:corpus}

\subsection{Corpus}
\label{sec:corpus-data}

The genuine data comprise recordings from 20 native speakers of English in PTDB-TUG \cite{pirker2011ptdb} and four Czech speakers of English recorded at V\v{S}B -- Technical University of Ostrava. Both groups read phonetically rich TIMIT prompts. The recordings were downsampled to 16~kHz from 48~kHz and 44.1~kHz, respectively (\cref{tab:corpus}). PTDB-TUG is distributed under the Open Database License 1.0 and its contents under the Database Contents License 1.0. Recording channel and language background differ between groups; comparisons between them are descriptive.

Sixteen PTDB-TUG speakers and all four V\v{S}B speakers served as cloning targets. Each contributed 50 genuine evaluation recordings (1,000 total). The remaining target-speaker recordings supplied classical ASV training data, enrollment utterances, and threshold-calibration data: 186 per speaker except F08 (184) and M11 (185). The other four PTDB-TUG speakers contributed only to classical ASV development and threshold calibration.

Each cloning system produced 25 recordings per target speaker, for 500 recordings per system. ElevenLabs and XTTS~v2 used the same four groups of ten evaluation recordings per speaker, each group defining one cloned voice. Qwen3-TTS used five individual references per speaker, each paired with a transcript generated by Whisper-large-v3 \cite{radford2023whisper}. The clones read short weather sentences and received no post-processing. ElevenLabs produced 16-bit PCM at 16~kHz; XTTS~v2 and Qwen3-TTS produced audio at 24~kHz.

Of the 1,000 genuine evaluation files, 820 served as cloning references. SHA-256 checks confirmed that references did not overlap ASV training, enrollment, or calibration material. Generation settings and the reference-to-clone mapping are available in \cite{partila2026dataset}. The median initial non-speech duration was 2.71~s for genuine recordings and at most 0.41~s for any generator. The genuine median speech-core duration was 2.64~s, compared with 6.36--7.82~s across generators (\cref{tab:corpus}). Thus, the principal difference is not necessarily total file duration: a genuine file can be long because it contains a reading pause.

\begin{table*}[!t]
\caption{Corpus composition and median durations. Each target speaker contributed 50 genuine evaluation recordings and 25 clones per system. Genuine duration statistics pool both recording sources. A cloned identity is a voice generated from one reference group. Speech-core durations use the boundaries defined in \cref{sec:ladder}.}
\label{tab:corpus}
\centering
\scriptsize
\setlength{\tabcolsep}{3pt}
\renewcommand{\arraystretch}{1.1}
\begin{tabular}{@{}p{1.8cm}p{3.0cm}p{1.6cm}p{1.9cm}p{2.1cm}p{1.5cm}p{1.4cm}p{1.0cm}p{1.4cm}@{}}
\toprule
Subset & Model / source & Target speakers & Files: train + enroll / eval. & References per identity & Native rate & Leading non-speech, \PO\ (s) & Speech (s) & File, \PO\ / \Sil\ (s)\\
\midrule
Genuine, PTDB-TUG & PTDB-TUG \cite{pirker2011ptdb} & 16 (+4 non-target) & 3,918 / 800 & -- & 48 $\rightarrow$ 16~kHz & 2.71 & 2.64 & 6.67 / 2.84\\
Genuine, V\v{S}B & own recordings & 4 & 743 / 200 & -- & 44.1 $\rightarrow$ 16~kHz & \multicolumn{3}{c}{(included above)}\\
ElevenLabs & \texttt{eleven\_}\allowbreak\texttt{multilingual\_v2}, Instant Voice Cloning & 20 & -- / 500 & 10 (4 identities) & 16~kHz & 0.03 & 6.36 & 6.64 / 6.56\\
XTTS~v2 & \texttt{xtts\_v2}, zero-shot & 20 & -- / 500 & 10 (4 identities) & 24~kHz & 0.00 & 7.82 & 8.53 / 8.02\\
Qwen3-TTS & \texttt{Qwen3-TTS-12Hz-}\allowbreak\texttt{1.7B-Base} & 20 & -- / 500 & 1 + transcript (5 identities) & 24~kHz & 0.41 & 7.07 & 8.15 / 7.27\\
\bottomrule
\end{tabular}

\end{table*}

\subsection{Evaluation conditions}
\label{sec:ladder}

\begin{figure*}[!t]
\centering
\IfFileExists{figures/T_fig1_protocol.pdf}{%
  \includegraphics[width=\textwidth]{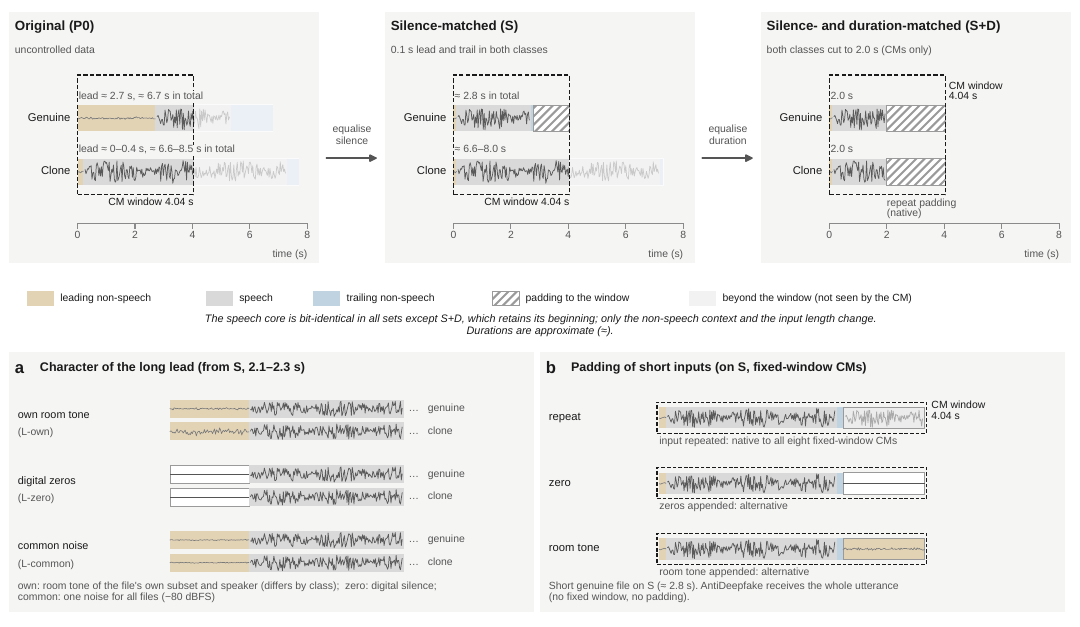}}{%
  \fbox{\parbox[c][0.573\textwidth][c]{\dimexpr\textwidth-2\fboxsep-2\fboxrule}{\centering\textcolor{red}{\textbf{[placeholder: figures/T\_fig1\_protocol.pdf (v7.2), 7.16 in $\times$ 4.1 in]}}}}}
\caption{Evaluation conditions. Top: original recordings (\PO), matched leading and trailing non-speech duration (\Sil), and matched edge and file duration (\SD). Bottom: the long-lead branch varies the content of the leading segment; the padding branch compares repetition, zeros, and room tone on the same \Sil files. Hatching denotes padding; faded samples lie beyond the window. Bars use a common time scale and approximate class medians. \Sil and the long-lead conditions preserve the speech core sample for sample. \SD retains a 2-s prefix of \Sil with a 5-ms fade-out.}
\label{fig:protocol}
\end{figure*}

A recording $x[n]$, $n = 0,\dots,|x|-1$, is processed at $f_s = 16$~kHz. Its speech core $x[a_x{:}b_x)$, of length $c_x = b_x - a_x$, extends from the first detected speech onset to the last offset; it includes internal pauses. We obtain initial boundaries with Silero VAD 6.2.3 \cite{silero_vad} and refine them using an energy threshold relative to the file's noise floor. A condition $\kappa$ concatenates a leading segment $\ell_\kappa(x)$ of length $\lambda_\kappa(x)$, the core, and a trailing segment $r_\kappa(x)$:
\begin{equation}
\begin{split}
y = T_\kappa(x) &= \ell_\kappa(x) \,\Vert\, x[a_x{:}b_x) \,\Vert\, r_\kappa(x), \\
|\ell_\kappa(x)| &= \lambda_\kappa(x),
\end{split}
\label{eq:compose}
\end{equation}
so that the core is preserved sample for sample:
\begin{equation}
y[\lambda_\kappa(x) + n] = x[a_x + n], \qquad n = 0,\dots,c_x - 1 .
\label{eq:invariant}
\end{equation}
We verified this identity for every file in \Sil, \Lown, \Lzero, and \Lcommon. The same construction rules apply to genuine and cloned recordings (\cref{fig:protocol}; \cref{tab:cond}).

\begin{itemize}
\item \emph{Original (\PO).} Use the file as recorded or generated.
\item \emph{Silence-matched (\Sil).} Retain 0.1~s of non-speech on each side of the core. Use the file's adjacent non-speech and supplement it with room tone when necessary. This matches edge duration, not background content or the non-speech share after padding.
\item \emph{Silence- and duration-matched (\SD).} Retain the first $D = 2.0$~s of each eligible \Sil\ file,
\begin{equation}
y' = R_D(y) = y[0{:}D f_s) ,
\label{eq:duration}
\end{equation}
where a file is eligible if $|y| \ge D f_s$, and apply a 5-ms fade-out at the end.
Exclude the 70 genuine files shorter than 2.0~s. The retained prefix otherwise matches \Sil sample for sample.
\end{itemize}

The \emph{long-lead branch} starts from \Sil. For each file, draw one leading duration uniformly between 2.1 and 2.3~s and use it in all three comparisons; retain 0.1~s of trailing non-speech. A 5-ms cross-fade lies entirely within the leading segment. \Lown uses room tone from the file's subset and speaker; \Lzero uses digital zeros; \Lcommon uses the same noise at $-80$ dBFS for every file. \Lown matches duration but not level or content: median leading-segment RMS levels were $-72.7$ dBFS for genuine files, $-64.2$ for ElevenLabs, $-70.4$ for Qwen3-TTS, and $-57.8$ for XTTS~v2.

We scored all 14 CMs on \PO, \Sil, and the long-lead branch, and ten on \SD. On \Sil we compared three padding rules for all eight fixed-window CMs. On \SD we also compared repeat and zero padding for the four ASVspoof 2019 LA models. ASV was evaluated on \PO, \Sil, and \Lown; the tandem cascade was evaluated on \Sil only.

\begin{table*}[!t]
\caption{Evaluation conditions and median non-speech share in the CM input window. The class gap, $\Delta\rho$, is the genuine median minus the clone median, in percentage points, calculated before rounding. Zero and room-tone padding share a mask but not a waveform.}
\label{tab:cond}
\centering
\footnotesize
\setlength{\tabcolsep}{3pt}
\renewcommand{\arraystretch}{1.05}
\begin{tabular}{@{}p{3.5cm}p{4.9cm}p{1.6cm}p{1.8cm}rrr@{}}
\toprule
Condition & Construction & Genuine / clone files & Padding & $\rho$ gen.\ (\%) & $\rho$ clones (\%) & $\Delta\rho$ (pp)\\
\midrule
Original (\PO) & as recorded / generated & 1,000 / 1,500 & any & 67.4 & 0.7 & 66.6\\
\addlinespace[1pt]
Silence-matched (\Sil) & Eq.~\eqref{eq:compose}, $\lambda = |r| = 0.1\,f_s$ & 1,000 / 1,500 & zero / room tone & 34.5 & 2.5 & 32.0\\
 &  &  & repeat & 7.4 & 2.5 & 5.0\\
\addlinespace[1pt]
Silence- and duration-matched (\SD) & Eq.~\eqref{eq:duration} applied to \Sil, $D = 2.0$~s & 930 / 1,500 & zero / room tone & 52.9 & 52.9 & 0.0\\
 &  &  & repeat & 5.9 & 5.9 & 0.0\\
\addlinespace[1pt]
Long lead (\Lown, \Lzero, \Lcommon) & Eq.~\eqref{eq:compose}, $\lambda \sim \mathcal{U}(2.1, 2.3)\,f_s$; own room tone / zeros / common noise & 1,000 / 1,500 & any & 54.8 & 54.4 & 0.5\\
\bottomrule
\end{tabular}

\end{table*}

\subsection{Systems and input processing}
\label{sec:systems}

\emph{ASVspoof 2019 LA.} We used official weights for AASIST and AASIST-L \cite{jung2022aasist}. We trained RawGAT-ST \cite{tak2021rawgat} and RawNet2 \cite{tak2021rawnet2} using the AASIST repository (commit \texttt{a04c9863}), changing only the data path and a NumPy compatibility issue. In the order listed, the four models achieved evaluation-partition EERs of 0.83\,\%, 0.99\,\%, 1.51\,\%, and 4.91\,\%. The training recipe used the evaluation partition in checkpoint selection for the two models we trained; their in-domain results are therefore optimistic. RawGAT-ST did not reproduce the published 1.06\,\% EER \cite{tak2021rawgat}.

\emph{ASVspoof 5.} We used the official AASIST checkpoint \cite{wang2024asvspoof5} (commit \texttt{cf7bb03}) and trained RawNet2 with the official recipe and seed 1234, selecting the epoch with the lowest development EER. Both reproduced the published baselines. We also fine-tuned XLS-R 300M \cite{babu2022xlsr} with AASIST \cite{tak2022wav2vec} and SLS \cite{zhang2024sls} back ends on the training partition, using RawBoost \cite{tak2022rawboost} and seed 1234. We retained the first-epoch checkpoints; their evaluation EERs were 6.95\,\% and 6.94\,\%, respectively.

\emph{Multi-corpus models.} The six AntiDeepfake checkpoints \cite{ge2025antideepfake} were trained on 29 sources, including ASVspoof 2019 LA, ASVspoof 2021 LA and DF, ASVspoof 5, and MLAAD \cite{muller2024mlaad}. Their front ends include MMS \cite{pratap2023mms}, XLS-R \cite{babu2022xlsr}, and wav2vec 2.0. The suffix \texttt{nda} denotes training without data augmentation \cite{nii_antideepfake_hf}. MLAAD includes XTTS~v2 output. ElevenLabs is not listed among the training sources; Qwen3-TTS \cite{hu2026qwen3tts} postdates the checkpoints.

\emph{Detector input.} At evaluation, each single-corpus model reads the first $N$ samples of its input ($N = $ \nWindow; \nWindowRN\ for ASVspoof~5 RawNet2). The AASIST-based training recipes instead crop long recordings at a random position. All eight models were trained with repeat padding, our default for these comparisons. An input $y$ shorter than the window is padded by rule $\pi$, which appends zeros, repeats the file, or appends room tone $\eta$ obtained as for \Lown:
\begin{equation}
u_\pi[n] =
\begin{cases}
y[n], & n < \min(|y|, N),\\
0, & |y| \le n < N,\ \pi = \text{zero},\\
y[n \bmod |y|], & |y| \le n < N,\ \pi = \text{repeat},\\
\eta[n - |y|], & |y| \le n < N,\ \pi = \text{room}.
\end{cases}
\label{eq:padding}
\end{equation}
On \Sil, \nShortGen{} of the 1,000 genuine files and none of the clones were shorter than the \nWindow-sample window (\nShortGenRN{} for the \nWindowRN-sample window). AntiDeepfake receives the whole utterance rather than the fixed input used by the single-corpus models.

\emph{Non-speech score.} Let $m_y[n] = 1$ if sample $n$ belongs to the leading or trailing segment of $y$ and 0 otherwise; pauses inside the core count as speech. In the window, $\tilde m_\pi[n] = m_y[n]$ for $n < |y|$. For $n \ge |y|$, $\tilde m_\pi[n] = 1$ under zero and room-tone padding, and $\tilde m_\pi[n] = m_y[n \bmod |y|]$ under repeat padding, which repeats the mask along with the waveform. The non-speech share $\rho$ \emph{after} cropping and padding, and the class gap $\Delta\rho$, are
\begin{equation}
\begin{split}
\rho_\pi(y) &= \frac{1}{N} \sum_{n=0}^{N-1} \tilde m_\pi[n], \\
\Delta\rho_\pi(\kappa) &= \operatorname*{med}_{x \in \mathcal{G}} \rho_\pi(T_\kappa(x)) - \operatorname*{med}_{x \in \mathcal{C}} \rho_\pi(T_\kappa(x)),
\end{split}
\label{eq:rho}
\end{equation}
where $\mathcal{G}$ and $\mathcal{C}$ are the genuine and cloned recordings. The class gap is the genuine median minus the clone median, in percentage points. Neither quantity depends on learned model parameters. Unlike the difference of medians, the EER obtained by scoring each file with $\rho$ reflects overlap between the score distributions. On \PO and in the long-lead branch, fewer than 6\,\% of genuine files require padding, and the padding rule does not change the reported medians.

\emph{Speaker verification.} We implemented GMM-UBM \cite{reynolds2000gmm} and i-vector/PLDA \cite{dehak2011ivector} in MATLAB R2024a as closed-set baselines trained separately for each condition on the target speakers. The pretrained SpeechBrain x-vector and ECAPA-TDNN systems \cite{snyder2018xvector,desplanques2020ecapa,ravanelli2021speechbrain,sb_ecapa_card,sb_xvect_card} were trained on VoxCeleb \cite{nagrani2017voxceleb}. We ran them without a speech detector and used cosine similarity to the mean of one or five normalized enrollment embeddings. The six configurations share enrollment files, none of which occurs in the calibration pool. All inputs are resampled to 16~kHz. \cref{tab:sys} gives the system-specific settings.

\begin{table*}[!t]
\caption{Systems, training data, input processing, and operating thresholds. The eight fixed-window CMs use repeat padding in the main results. For ASVspoof 5 the threshold is the development EER point; for ASVspoof 2019 LA zero is illustrative only.}
\label{tab:sys}
\centering
\footnotesize
\setlength{\tabcolsep}{3pt}
\renewcommand{\arraystretch}{1.1}
\begin{tabular}{@{}p{3.4cm}p{3.4cm}p{5.8cm}p{1.5cm}p{2.4cm}@{}}
\toprule
System & Training data & Input and front end & Short inputs & Threshold\\
\midrule
AASIST, AASIST-L & ASVspoof 2019 LA (official weights) & first \nWindow\ samples, raw waveform & repetition & 0 (nominal)\\
RawGAT-ST, RawNet2 & ASVspoof 2019 LA (ours) & first \nWindow\ samples, raw waveform & repetition & 0 (nominal)\\
AASIST & ASVspoof 5 (official checkpoint) & first \nWindow\ samples, raw waveform & repetition & $\thetadev = \nThrAasist$\\
RawNet2 & ASVspoof 5 (ours) & first \nWindowRN\ samples, raw waveform & repetition & $\thetadev = \nThrRawnet$\\
XLS-R+AASIST & ASVspoof 5 (ours) & first \nWindow\ samples, XLS-R 300M & repetition & $\thetadev = \nThrXlsrAasist$\\
XLS-R+SLS & ASVspoof 5 (ours) & first \nWindow\ samples, XLS-R 300M & repetition & $\thetadev = \nThrXlsrSls$\\
AntiDeepfake (6 variants) & 29 sources incl.\ ASVspoof 2019, 2021, 5, MLAAD & whole utterance, MMS, XLS-R, or wav2vec~2.0 & -- & 0\\
GMM-UBM & our training and enrollment set & 13 MFCC (40~ms / 10~ms); longest segment from \texttt{detectSpeech}; 32-component UBM, MAP with relevance 16 & -- & EER and 0.1\,\% FAR, calibration pool\\
i-vector/PLDA & our training and enrollment set & 20 MFCC + $\Delta$ + $\Delta\Delta$ (25~ms / 10~ms); own speech detector; UBM 128, TV rank 64, LDA 16, PLDA 16 & -- & EER and 0.1\,\% FAR, calibration pool\\
x-vector, ECAPA-TDNN (1 or 5 enrollments) & VoxCeleb (pretrained, SpeechBrain) & whole utterance; cosine scoring & -- & EER and 0.1\,\% FAR, calibration pool\\
\bottomrule
\end{tabular}
\end{table*}

\subsection{Decisions, metrics, and statistics}
\label{sec:metrics}

Each CM score $s(\cdot)$ is the bona fide logit minus the spoof logit. For a set of trials $\mathcal{X}_g$, where $g$ denotes the genuine trials or a set of clones, the acceptance at threshold $\theta$ is
\begin{equation}
A_g(\theta) = \frac{1}{|\mathcal{X}_g|} \sum_{x \in \mathcal{X}_g} \mathbf{1}\!\left[ s(x) > \theta \right].
\label{eq:acceptance}
\end{equation}
On data $\mathcal{D}$, with $A_{\text{gen}}$ and $A_{\text{clone}}$ the acceptance of its genuine trials and of its clones, the EER and its threshold $\theta^\star$ satisfy
\begin{equation}
\theta^\star(\mathcal{D}): \; 1 - A_{\text{gen}}(\theta^\star) = A_{\text{clone}}(\theta^\star) =: \mathrm{EER}(\mathcal{D}),
\label{eq:eer}
\end{equation}
and we report EER pooled over the three generators and separately for each generator.
A group mean is the arithmetic mean of model-specific pooled EERs, not an EER computed by combining scores from different models.

No CM operating threshold was selected on the study corpus. For ASVspoof 5, we use each model's EER threshold on its development partition, $\thetadev$. AntiDeepfake uses its distributed default of zero. For the ASVspoof 2019 LA models, zero is illustrative only: the reference code specifies no threshold, and class-weighted cross-entropy does not make zero an equal-posterior point. EER measures discrimination; acceptance at a transferred threshold also depends on calibration \cite{brummer2006application,vanleeuwen2007introduction}. For ASV we report decisions at two thresholds selected on a 24-speaker calibration pool under the matching condition: the EER threshold and the threshold corresponding to 0.1\,\% false acceptance on that pool.

On \Sil, the tandem cascade accepts a trial only when both the ASV and CM scores exceed their respective thresholds, $\theta_{\mathrm{asv}}$ and $\theta_{\mathrm{cm}}$. We fix ASV at its calibration-pool EER threshold. The trial list contains 1,000 target, 19,000 non-target, and 1,500 spoofed trials. With $C_{\mathrm{miss}} = 1$, the normalized actual a-DCF \cite{shim2024adcf} is
\begin{equation}
\text{a-DCF}(\theta_{\mathrm{cm}}) =
\frac{\pi_{\mathrm{tar}} P_{\mathrm{miss}}^{\mathrm{tar}} + C_{\mathrm{fa}} \left( \pi_{\mathrm{non}} P_{\mathrm{fa}}^{\mathrm{non}} + \pi_{\mathrm{spf}} P_{\mathrm{fa}}^{\mathrm{spf}} \right)}
     {\min\!\left\{ \pi_{\mathrm{tar}},\; C_{\mathrm{fa}} (\pi_{\mathrm{non}} + \pi_{\mathrm{spf}}) \right\}},
\label{eq:adcf}
\end{equation}
with $\pi_{\mathrm{tar}} = 0.9405$, $\pi_{\mathrm{non}} = 0.0095$, $\pi_{\mathrm{spf}} = 0.05$, and $C_{\mathrm{fa}} = 10$, where $P_{\mathrm{fa}}^{\mathrm{spf}}$ is the mean across generators. The three terms of the numerator are the costs of rejected target users, accepted impostors, and accepted clones. Under these parameters, a cost above 1 is worse than accepting every trial. We report cascades for ASVspoof 5 and AntiDeepfake, not for the ASVspoof 2019 models with nominal thresholds.

We obtained percentile intervals from $B = 1{,}000$ speaker-level bootstrap replicates \cite{efron1993bootstrap,bolle2004subsets}. Each replicate samples 20 target speakers with replacement and includes their trials. Paired contrasts between conditions $\kappa_1$ and $\kappa_2$ use the same resampled speakers for both and, for \SD, only files present in both:
\begin{equation}
\begin{split}
\Delta^{(b)} &= \mathrm{EER}^{(b)}(\kappa_2) - \mathrm{EER}^{(b)}(\kappa_1), \\
\mathrm{CI}_{95} &= \left[ \Delta_{(2.5)},\, \Delta_{(97.5)} \right],
\end{split}
\label{eq:bootstrap}
\end{equation}
for $b = 1,\dots,B$, where $\mathrm{EER}^{(b)}$ is the EER in replicate $b$ and the interval spans the 2.5th and 97.5th percentiles of $\Delta^{(b)}$.
With 20 target speakers, we interpret the intervals descriptively. We call a paired change significant when its 95\,\% interval excludes zero. Holm adjustment within contrast families, using bootstrap sign proportions from 10,000 replicates, did not change the contrasts on which our conclusions depend. For an individual EER, an interval containing 50\,\% is not evidence of a difference from chance; we use \emph{worse than chance} only when the lower bound exceeds 50\,\%.

\section{Results}
\label{sec:results}

The non-speech score provides a reference for interpreting the detector results (\cref{tab:cond,tab:cm}). Under repeat padding, the median class gap was 66.6 percentage points on \PO, 5.0 on \Sil, 0.0 on \SD, and 0.5 in the long-lead branch. Yet the EER of the non-speech score changed little from \PO (3.6\,\%) to \Sil (4.0\,\% with either repeat or zero padding). A smaller difference between medians need not imply greater overlap: on \Sil, the score still distinguished most short genuine files from the longer clones. On \SD, all clones and 97.3\,\% of genuine files had the same non-speech share. The remaining 25 genuine files retained part of the trailing segment because their cores were shorter than 1.9~s. The resulting score-only EER was 49.3\,\% (95\,\% interval: 49.0--49.6\,\%). Per-trial scores are available in \cite{partila2026dataset}. None of the systems explicitly used the different texts read by genuine and cloned speakers.

\begin{table}[!t]
\caption{Model-specific EERs pooled across generators under native input processing, with 95\,\% speaker-bootstrap intervals. AntiDeepfake entries are ranges across models (six on \PO and \Sil; two on \SD). The final rows give the EER of the non-speech score alone and the median class gap under repetition.}
\label{tab:cm}
\centering
\scriptsize
\setlength{\tabcolsep}{2.5pt}
\renewcommand{\arraystretch}{1.05}
\begin{tabular}{@{}lccc@{}}
\toprule
Model & \PO & \Sil & \SD\\
\midrule
\multicolumn{4}{@{}l}{\emph{ASVspoof 2019 LA}}\\
AASIST & 16.7 [14.3; 19.4] & 52.5 [48.9; 57.0] & 41.6 [38.7; 45.0]\\
AASIST-L & 21.2 [17.9; 25.0] & 51.7 [48.1; 54.9] & 43.1 [40.0; 45.2]\\
RawGAT-ST & 26.2 [22.0; 30.8] & 54.3 [50.9; 58.1] & 47.6 [45.1; 50.8]\\
RawNet2 & 36.1 [33.1; 40.6] & 48.2 [45.2; 51.6] & 42.5 [40.0; 44.5]\\
\addlinespace[1pt]
\multicolumn{4}{@{}l}{\emph{ASVspoof 5}}\\
AASIST & 39.9 [34.3; 45.1] & 44.8 [39.4; 49.7] & 43.1 [38.7; 48.0]\\
RawNet2 & 59.0 [55.9; 61.5] & 47.6 [44.1; 51.3] & 48.5 [45.1; 52.2]\\
XLS-R+AASIST & 16.9 [13.4; 22.6] & 37.1 [34.9; 38.8] & 43.0 [40.4; 45.7]\\
XLS-R+SLS & 51.7 [44.5; 58.3] & 42.3 [38.9; 45.5] & 40.7 [37.5; 43.5]\\
\addlinespace[1pt]
\multicolumn{4}{@{}l}{\emph{Many corpora}}\\
AntiDeepfake & 4.7--15.1 & 12.3--26.2 & 15.9--21.2\\
\midrule
$\rho$ only (either padding) & 3.6 [1.2; 4.7] & 4.0 [2.5; 6.3] & 49.3 [49.0; 49.6]\\
$\Delta\rho$ (pp), repeat & 66.6 & 5.0 & 0.0\\
\bottomrule
\end{tabular}

\end{table}

\subsection{Original and silence-matched recordings}
\label{sec:results-a}

\begin{figure}[!t]
\centering
\includegraphics[]{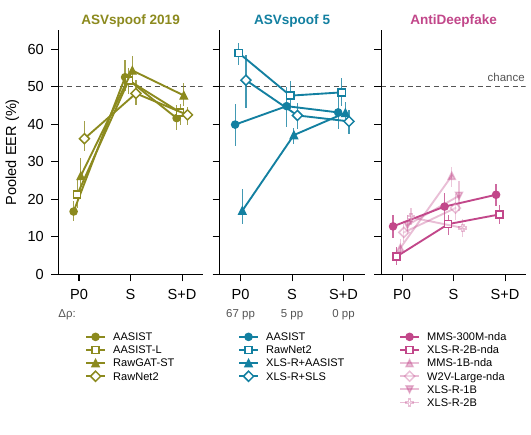}
\caption{Pooled EER on \PO, \Sil, and \SD with native input processing. Intervals are 95\,\% speaker-bootstrap intervals. Color identifies the training group; the dashed line marks 50\,\% EER. Axis annotations give the median class gap in non-speech share under repetition. Six AntiDeepfake checkpoints were evaluated on \PO and \Sil; two were evaluated on \SD.}
\label{fig:ladder}
\end{figure}

Matching edge duration changed the pooled EER of every CM significantly, but not always in the same direction (\cref{tab:cm}; \cref{fig:ladder}). For the four ASVspoof 2019 LA models, EER rose by 12.1--35.8 percentage points, reaching 48.2--54.3\,\%. The intervals included 50\,\% for AASIST, AASIST-L, and RawNet2; the lower bound exceeded 50\,\% for RawGAT-ST. Among the ASVspoof 5 models, EER increased by 20.2 points for XLS-R+AASIST and 4.9 points for AASIST, but decreased for XLS-R+SLS and RawNet2. ASVspoof 5 RawNet2 had performed worse than chance on \PO.

For five AntiDeepfake checkpoints, EER rose by 5.3--19.3 points. For XLS-R-2B, it fell by 2.8 points (paired interval: $-4.4$ to $-1.6$). The change from \PO to \Sil alters both non-speech duration and file length: whole-utterance models receive about 3.8~s less genuine audio. This comparison cannot attribute the change to silence alone. Nor does performance on the original files provide an upper or lower bound on performance after matching.

\begin{table*}[!t]
\caption{Mean model-specific pooled EER (\%) by training group and input condition. Parentheses give the range across models, not a confidence interval. Repeat padding is native to all eight fixed-window CMs; $\Delta\rho$ is the median class gap defined in Eq.~\eqref{eq:rho}.}
\label{tab:pad}
\centering
\footnotesize
\setlength{\tabcolsep}{4pt}
\renewcommand{\arraystretch}{1.05}
\begin{tabular}{@{}llrccc@{}}
\toprule
Condition & Padding & $\Delta\rho$ (pp) & ASVspoof 2019 (4) & ASVspoof 5 baselines (2) & ASVspoof 5 XLS-R (2)\\
\midrule
\Sil & repeat (native) & 5.0 & 51.7 (48.2--54.3) & 46.2 (44.8--47.6) & 39.7 (37.1--42.3)\\
\Sil & zero & 32.0 & 27.8 (21.9--37.1) & 46.6 (40.1--53.1) & 46.5 (29.8--63.1)\\
\Sil & room tone & 32.0 & 26.6 (21.9--36.9) & 29.2 (24.5--33.9) & 44.1 (30.5--57.7)\\
\addlinespace[1pt]
\SD & repeat (native) & 0.0 & 43.7 (41.6--47.6) & 45.8 (43.1--48.5) & 41.9 (40.7--43.0)\\
\SD & zero & 0.0 & 47.6 (45.3--50.7) & -- & --\\
\addlinespace[1pt]
\Lown & native & 0.5 & 53.7 (49.4--56.4) & 63.7 (60.9--66.4) & 29.6 (26.5--32.7)\\
\Lzero & native & 0.5 & 55.7 (53.1--57.8) & 52.7 (49.4--56.0) & 44.2 (44.2--44.3)\\
\Lcommon & native & 0.5 & 55.7 (53.4--57.8) & 52.5 (48.9--56.0) & 43.8 (43.4--44.1)\\
\bottomrule
\end{tabular}

\end{table*}

\subsection{Input padding and utterance duration}
\label{sec:results-c}

\begin{figure}[!t]
\centering
\figorph{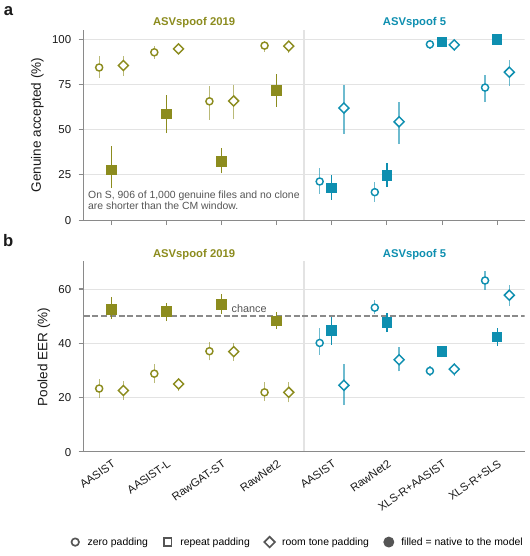}{\columnwidth}{3.65in}{figures/T\_fig3\_padding.pdf, 3.5 in wide}
\caption{Genuine acceptance at fixed thresholds (top) and pooled EER (bottom) on the same silence-matched files. Symbols distinguish native repeat padding from zero and room-tone padding. For ASVspoof 2019 LA, acceptance at zero is illustrative; for ASVspoof 5, thresholds were selected on the development partition. The dashed EER reference marks 50\,\%. \cref{tab:pad} gives the group means.}
\label{fig:padding}
\end{figure}

On \Sil, only genuine files required padding. For the four ASVspoof 2019 LA models, mean EER was 51.7\,\% with native repeat padding, 27.8\,\% with zeros, and 26.6\,\% with room tone (\cref{tab:pad}; \cref{fig:padding}). Switching from zeros to repetition increased EER by 17.2--29.2 percentage points for individual models; all four paired changes were significant. Zero and room-tone padding increased the median class gap in non-speech share from 5.0 to 32.0 points. These comparisons use identical files, so the change in detector performance can be attributed to the padding rule. Our earlier pipeline used zero padding; it exposed the genuine class alone to a non-speech tail.

At the nominal threshold, the same models accepted 27.6--71.5\,\% of genuine trials with repetition, compared with 65.6--96.4\,\% with zeros. With repetition, EER for Qwen3-TTS was 51--65\,\%, and three of the four intervals lay above 50\,\%. Repetition therefore did not remove the class dependence of input processing: only short genuine recordings were repeated.

The ASVspoof 5 models responded differently. Replacing repetition with room tone reduced mean EER to 29.2\,\% for the two raw-waveform baselines. Genuine acceptance rose from 17.8\,\% to 61.9\,\% for AASIST and from 24.5\,\% to 54.3\,\% for RawNet2. Room tone improved XLS-R+AASIST but pushed XLS-R+SLS above chance EER. An average across the two XLS-R models would obscure this difference.

After duration matching, all files required padding. On the \nFilesBoth{} files present in both \Sil and \SD, pooled EER under native padding fell significantly for each ASVspoof 2019 LA model, by 5.7--10.5 points. Their \SD EERs ranged from 41.6\,\% to 47.6\,\%; their mean EER was 43.7\,\% with repetition and 47.6\,\% with zeros. Among the ASVspoof 5 models, only XLS-R+AASIST showed a significant change from \Sil (+5.9 points). EER rose significantly for both AntiDeepfake variants tested on \SD, to 15.9\,\% and 21.2\,\%.

Across all eight single-corpus models, pooled \SD EERs were 40.7--48.5\,\%. Six intervals excluded 50\,\%; the exceptions were ASVspoof 2019 LA RawGAT-ST and ASVspoof 5 RawNet2. No single-corpus model achieved an EER below 40\,\% for more than one generator (\cref{tab:gen}). For example, ASVspoof 2019 LA RawNet2 and ASVspoof 5 XLS-R+SLS achieved 16.0\,\% and 12.8\,\%, respectively, for XTTS~v2, whereas ASVspoof 5 AASIST achieved 22.2\,\% for Qwen3-TTS. Text, speaking style, and recording channel still differed between classes.

\begin{table}[!t]
\caption{EER (\%) by generator after matching silence and duration (\SD), with native repeat padding. Brackets give 95\,\% speaker-bootstrap intervals.}
\label{tab:gen}
\centering
\scriptsize
\setlength{\tabcolsep}{2.5pt}
\renewcommand{\arraystretch}{1.05}
\begin{tabular}{@{}lccc@{}}
\toprule
Model & ElevenLabs & Qwen3-TTS & XTTS~v2\\
\midrule
\multicolumn{4}{@{}l}{\emph{ASVspoof 2019 LA}}\\
AASIST & 41.8 [39.0; 45.0] & 52.2 [48.2; 56.4] & 28.8 [22.4; 35.2]\\
AASIST-L & 45.4 [42.2; 48.8] & 52.6 [49.0; 56.2] & 28.2 [22.6; 32.8]\\
RawGAT-ST & 48.6 [46.4; 51.6] & 47.2 [44.6; 50.4] & 47.4 [38.8; 54.8]\\
RawNet2 & 47.4 [43.4; 49.8] & 55.0 [50.8; 60.4] & 16.0 [12.2; 19.4]\\
\addlinespace[1pt]
\multicolumn{4}{@{}l}{\emph{ASVspoof 5}}\\
AASIST & 54.0 [50.0; 58.4] & 22.2 [18.2; 25.6] & 47.6 [41.0; 54.8]\\
RawNet2 & 56.0 [52.2; 58.6] & 31.6 [27.8; 35.8] & 55.0 [50.4; 61.2]\\
XLS-R+AASIST & 46.6 [43.2; 50.0] & 49.4 [46.4; 52.8] & 27.2 [24.6; 30.2]\\
XLS-R+SLS & 48.2 [42.8; 53.4] & 50.6 [47.8; 54.0] & 12.8 [10.8; 15.6]\\
\bottomrule
\end{tabular}

\end{table}

Unlike the padding comparison on \Sil, \SD changes the available speech as well as exposure to padding: a file contains at most 1.9~s of the speech core after the 0.1-s lead. An earlier fixed-length study reported an increase in EER from 2.3\,\% to 7.8\,\% when input duration fell from 4~s to 2~s on ASVspoof 2021 LA \cite{rosello2023conformer}. We have no corresponding 2-s in-domain reference for our models, so that result cannot quantify the effect of shortening the speech here.

\subsection{Duration and content of the leading segment}
\label{sec:results-b}

The long-lead comparisons use the full-length \Sil files and change the leading segment. Its duration is held fixed for each file across the three variants. Non-speech occupied about 54--55\,\% of the window in both classes, with a median class gap of only 0.5 points (\cref{tab:cond}). ASVspoof 2019 LA EERs ranged from 49\,\% to 58\,\% across the three variants (\cref{tab:pad}); the models accepted almost all trials at their nominal threshold. Changing the lead content did not restore discrimination. This pattern is consistent with the symmetric non-speech intervention in \cite{rubio2026intervention}.

For the ASVspoof 5 raw-waveform baselines, the content of the lead mattered. With subset- and speaker-specific room tone, EER was 60.9\,\% for AASIST and 66.4\,\% for RawNet2. AASIST accepted 74.4\,\% of ElevenLabs clones and RawNet2 accepted 80.2\,\% of XTTS~v2 clones; both generators had higher median room-tone levels than the genuine recordings. Replacing room tone with zeros reduced the two EERs to 49.4\,\% and 56.0\,\%, respectively. Both changes were significant. The XLS-R models moved in the opposite direction: mean EER increased from 29.6\,\% with own room tone to 44.2\,\% with zeros, with a significant change for each model.

Across the three long-lead conditions, mean EER for AntiDeepfake ranged from 17.0\,\% to 19.8\,\%. Replacing digital zeros with shared noise at $-80$ dBFS produced no significant EER change for any single-corpus model. This comparison concerns near-silent noise, not arbitrary shared backgrounds.

\subsection{Decisions at transferred thresholds}
\label{sec:results-d}

\begin{figure}[!t]
\centering
\figorph{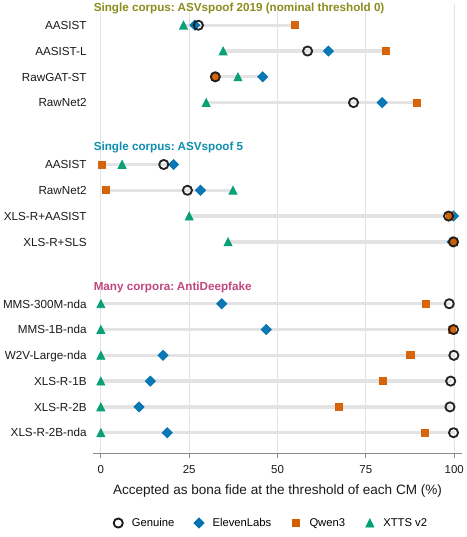}{0.88\columnwidth}{3.6in}{figures/T\_fig4\_thresholds.pdf, 3.1 in wide}
\caption{Acceptance of genuine trials and clones from each generator on \Sil under native input processing. Thresholds are the ASVspoof 5 development EER threshold, the AntiDeepfake default of zero, and an illustrative zero threshold for ASVspoof 2019 LA. Each point refers to one model and trial type.}
\label{fig:thresholds}
\end{figure}

On \Sil, with native padding, models trained on the same corpus made different errors at their respective operating thresholds (\cref{fig:thresholds}). At their ASVspoof 5 development thresholds, the AASIST and RawNet2 baselines accepted only 17.8\,\% and 24.5\,\% of genuine trials. The two XLS-R models accepted nearly all genuine trials but also 98.8--99.8\,\% of ElevenLabs and Qwen3-TTS clones. For comparison, the ASVspoof 2019 LA models accepted 27.6--71.5\,\% of genuine trials at zero; this threshold is illustrative, not a recommended operating point.

AntiDeepfake's per-generator EERs on \Sil ranged from 3.4\,\% to 10.6\,\% for ElevenLabs and from 23.6\,\% to 50.6\,\% for Qwen3-TTS. All six models achieved 0\,\% EER for XTTS~v2, which was represented in training. At their default threshold, they accepted almost all genuine trials and no XTTS~v2 clones. They accepted 10.8--46.8\,\% of ElevenLabs clones and 67.4--99.4\,\% of Qwen3-TTS clones. Thus, the pooled EER and the acceptance rate for an unseen generator describe different aspects of the same detector.

\subsection{Speaker verification and tandem decisions}
\label{sec:results-e}

On \Sil, the median speech-core duration was 2.6~s for genuine files and 6.4--7.8~s across generators. Clones therefore provided more speech for speaker verification. At their calibration-pool EER thresholds, the six ASV configurations accepted 81.2--100\,\% of clones across generators (\cref{tab:asv}). At the calibration-pool 0.1\,\% FAR point, ECAPA-TDNN with five enrollment recordings accepted 92.2--99.8\,\%. Only GMM-UBM rejected most clones at this second operating point, while accepting just 21.7\,\% of genuine trials. The FAR label describes threshold selection on the calibration pool, not a guaranteed test-set FAR.

\begin{table*}[!t]
\caption{Test-set acceptance (\%) for targets, impostors, and clones at ASV thresholds selected on calibration data. Clone entries are ranges across three generators. The 0.1\,\% FAR label identifies the calibration criterion, not the observed test FAR. Normalized actual a-DCF on \Sil is shown for ASV alone and for each CM group; ranges span CMs within a group. Under the stated costs and priors, values above 1 are worse than accepting every trial.}
\label{tab:asv}
\centering
\footnotesize
\setlength{\tabcolsep}{3pt}
\renewcommand{\arraystretch}{1.05}
\begin{tabular}{@{}lccccccccccc@{}}
\toprule
 & \multicolumn{3}{c}{\Sil, EER threshold} & \multicolumn{3}{c}{\Sil, FAR 0.1\,\%} & \PO, EER thr. & \multicolumn{4}{c}{a-DCF on \Sil}\\
\cmidrule(lr){2-4}\cmidrule(lr){5-7}\cmidrule(lr){8-8}\cmidrule(l){9-12}
ASV & genuine & impostors & clones & genuine & impostors & clones & clones & no CM & + AS5 base & + AS5 XLS-R & + AntiDeepfake\\
\midrule
GMM-UBM & 96.5 & 4.2 & 87.2--95.8 & 21.7 & 0.04 & 4.6--11.2 & 88.4--94.2 & 0.83 & 1.38--1.39 & 0.66--0.67 & 0.27--0.43\\
i-vector/PLDA & 98.6 & 1.2 & 91.4--98.8 & 91.9 & 0.11 & 74.0--89.0 & 93.0--99.2 & 0.82 & 1.37--1.38 & 0.65--0.66 & 0.25--0.42\\
ECAPA-TDNN (1) & 99.5 & 0.4 & 88.4--97.6 & 98.3 & 0.08 & 80.8--94.2 & 74.0--93.6 & 0.78 & 1.37 & 0.61--0.62 & 0.23--0.39\\
ECAPA-TDNN (5) & 98.8 & 0.0 & 81.2--97.8 & 99.7 & 0.06 & 92.2--99.8 & 78.8--96.8 & 0.76 & 1.37 & 0.61 & 0.24--0.40\\
x-vector (1) & 97.8 & 3.7 & 96.4--99.6 & 77.4 & 0.06 & 54.8--77.8 & 0.4--14.4 & 0.86 & 1.38--1.39 & 0.68--0.69 & 0.27--0.44\\
x-vector (5) & 97.5 & 1.2 & 99.0--100.0 & 91.5 & 0.03 & 85.6--96.8 & 0.0--4.2 & 0.88 & 1.38--1.39 & 0.69--0.70 & 0.28--0.45\\
\bottomrule
\end{tabular}

\end{table*}

On \PO, the x-vector configurations, run without a speech detector, accepted at most 14.4\,\% of clones, whereas ECAPA-TDNN accepted 74.0--96.8\,\%. For the classical systems, the \PO threshold came from their development split. With own room tone in the leading segment, x-vector accepted only 25--28\,\% of ElevenLabs clones. Comparisons between these conditions involve both the inputs and the condition-specific threshold.

On \Sil, ASV alone yielded an a-DCF of 0.76--0.88. Adding an ASVspoof 5 raw-waveform baseline at its development threshold increased cost to 1.37--1.39, worse than accepting every trial. For ECAPA-TDNN and x-vector with five enrollment recordings, target misses alone contributed 1.20--1.31 to the normalized cost. Adding an XLS-R CM instead reduced cost to 0.61--0.70, although many ElevenLabs and Qwen3-TTS clones were still accepted. AntiDeepfake yielded the lowest costs (0.23--0.45); accepted Qwen3-TTS clones accounted for most of the remaining cost.

\section{Discussion}
\label{sec:discussion}

\subsection{What the controls establish}
\label{sec:mechanisms}

The strongest evidence for an evaluator-side effect comes from changing only the padding on \Sil. The genuine and cloned files, speech boundaries, model parameters, and evaluation trials were fixed. Under zero padding, short genuine files acquired a non-speech tail; no clone did. Under native padding, those same genuine files contained repeated audio. This change alone moved mean EER for the ASVspoof 2019 LA group by nearly 24 percentage points. It also changed genuine acceptance at a fixed threshold. These results extend earlier findings on silence \cite{zhang2021silence,muller2021silence,zhang2023silence,liu2023asvspoof2021,rubio2026intervention} to the signal presented to the classifier \emph{after} the file has been read. They do not establish that non-speech is the only cue or that duration has no independent effect.

ASVspoof 5 was designed to reduce non-speech mismatches \cite{wang2026asvspoof5db}, yet its models remained sensitive to the signal used for padding and to the content of the leading segment. The raw-waveform baselines and XLS-R models responded in opposite directions to own room tone versus zeros. Prior attribution work also found architecture-dependent responses \cite{stanek2026hear}, although its WavLM-based models and in-domain analyses differ from our XLS-R interventions. The studies therefore support a narrower conclusion: dependence on non-speech cannot be inferred from the training corpus alone.

The two AntiDeepfake checkpoints evaluated on \SD retained substantially lower EERs than the single-corpus models. They differ in training-data composition, model size, whole-utterance processing, and exposure to XTTS~v2. Our design cannot separate these factors \cite{huang2025datacentric,dao2026comparison}. Nor does their advantage in pooled EER imply reliable decisions at the default threshold: most clones from one unseen generator were accepted on \Sil.

\subsection{Four checks for fixed-window evaluations}
\label{sec:checks}

\begin{enumerate}
\item \textbf{Report padding exposure by class.} Give both the number and the fraction of genuine and cloned files shorter than the evaluation window. On \Sil, the counts were \nShortGen{} of 1,000 genuine files and none of 1,500 clones.
\item \textbf{Score the input without a classifier.} Alongside detector EER, report the EER obtained using only the non-speech share of the processed window under each padding rule. A median difference alone does not reveal how well the distributions separate.
\item \textbf{Separate padding from duration.} When classes differ in duration, compare at least two padding rules on the same files, including the rule used in training. Report the silence- and duration-matched control separately, together with exclusions and the amount of speech retained.
\item \textbf{Report threshold decisions by generator.} Give clone acceptance at the stated operating threshold alongside pooled EER. Identify generators represented in training and distinguish them from generators not known to have been seen \cite{borodin2026travel,wang2026asvspoof5eval,brummer2006application}.
\end{enumerate}

Before scoring, audit leading and trailing non-speech, file duration, and digital zeros by class and generator. Verify resampling for every system: in our first evaluation, reading 24-kHz clones as 16-kHz inputs made both classical ASV systems appear to reject them. Releasing per-trial scores lets others check these comparisons. Fixed-window leaderboards \cite{dowerah2026arena} could report padding exposure, the classifier-free reference, and per-generator acceptance alongside the ranking.

\subsection{Security interpretation}
\label{sec:attacker}

The long-lead comparison also tests sensitivity to non-speech before the utterance. At their nominal threshold, the ASVspoof 2019 LA models showed a substantial increase in clone acceptance in \Lzero; AntiDeepfake did not show a corresponding increase. Because the former threshold is illustrative, these results establish sensitivity under the tested protocol, not a failure rate for a deployed system. A front-end speech detector would change which leading samples reach the CM; its effect on end-to-end decisions would require a separate evaluation.

\subsection{Limitations}
\label{sec:limitations}

\emph{Corpus and trial construction.} The study covers 20 target speakers, three generators, and English speech. The two genuine recording sources differ in channel and language background. Genuine speakers and clones read different texts and differ in speaking style and channel. Residual discrimination cannot therefore be attributed solely to synthesis. Enrollment, test, and cloning references came from the same session. Cloning references overlap the genuine evaluation set, although not training, enrollment, or calibration material. On \Sil the clones contain more speech than the genuine trials, an advantage for ASV. ASV and the tandem systems were not evaluated on \SD.

\emph{Controls and detector inputs.} \SD covers ten of 14 CMs, excludes 70 short genuine recordings, and retains at most 1.9~s of the core. We did not evaluate these same models on their own in-domain test data at 2~s. The conditions and non-speech score depend on the boundaries estimated by Silero VAD and the energy rule. \Lcommon uses noise near digital silence; it does not test a shared background at a natural recording level. The level change at the speech boundary differs by subset \cite{partila2026dataset}. We did not audit cloned room tone for generator-specific traces or control for a possible ElevenLabs service mark \cite{muller2026watermark}. Our earlier use of zero padding for the ASVspoof 2019 models differed from their training recipe. The revised native-padding pipeline reproduced the reference loader's decisions in all 24 model--condition cells checked \cite{partila2026dataset}.

\emph{Models and inference.} Zero is only a nominal threshold for the ASVspoof 2019 LA CMs. ASVspoof 5 RawNet2 and the two XLS-R models were each trained with one seed. We kept the first-epoch XLS-R checkpoints; the development partition informed model selection and threshold setting. Pooled EERs near 50\,\% can coexist with substantially lower EERs for an individual generator. Neither an aggregate nor a single-generator finding establishes general detection of synthesis.

\section{Conclusion}
\label{sec:conclusion}

On this corpus, the non-speech share of the original input window distinguished genuine recordings from clones about as well as the best of 14 detectors. Matching silence in the files did not remove the class difference at the model input: \nShortGen{} genuine recordings and no clones then required padding. Changing only how those files were padded reduced mean EER from 51.7\,\% to 27.8\,\% for four ASVspoof 2019 LA models. The lower error rate did not come from a change to the speech or to the detector.

Matching file duration removed the imbalance in padding exposure but shortened the available speech. Under this control, the eight single-corpus models had pooled EERs of 40.7--48.5\,\%, and none achieved an EER below 40\,\% for more than one generator. The two multi-corpus models tested retained lower pooled EERs, but the wider set of six accepted most clones of one unseen generator at the default threshold on silence-matched data. All six ASV configurations also accepted most silence-matched clones at their calibration-pool EER thresholds. These results concern the corpus and systems tested. For future evaluations, the key distinction is between what the preprocessing makes available as a class cue and what the system accepts at its operating threshold. The protocol, trial scores, and audio from four speakers are available to support those checks \cite{partila2026dataset,partila2026clones}.

\section*{Ethics Statement}
\label{sec:ethics}
The four V\v{S}B speakers were adult volunteers who gave informed consent to recording, voice cloning, and release of their recordings and clones for research. PTDB-TUG is distributed under the Open Database License 1.0, with its contents under the Database Contents License 1.0. We generated the ElevenLabs clones in November 2025 using Instant Voice Cloning with \texttt{eleven\_multilingual\_v2} \cite{elevenlabs}. All clones were used only as test material; none was used for model training in this study. We did not seek ethics committee review because the study used read speech from adult volunteers and a public corpus and involved no intervention on participants.

We release audio only for the four speakers who consented to release. The terms restrict use to research and prohibit redistribution, attempts to identify speakers, and use against deployed authentication systems. ElevenLabs clones may not be used to train AI models; XTTS~v2 clones are restricted to noncommercial use. Material is removed at a speaker's request. We do not release clones of PTDB-TUG speakers.

\section*{Data and Code Availability}
The Zenodo record \cite{partila2026dataset} (DOI: 10.5281/zenodo.24539652) contains the evaluation and cloning protocols, per-trial scores for all systems, trial lists, file manifests and checksums, reference-to-clone mappings, generation settings, available model configurations, and extended results. The V\v{S}B recordings and clones of the four consenting speakers are available in all conditions through Hugging Face \cite{partila2026clones} under the research terms stated there.

We do not redistribute PTDB-TUG recordings or clones of those speakers. Researchers can obtain the genuine recordings from the original distribution \cite{pirker2011ptdb} and reconstruct their evaluation conditions using the released scripts, segment lengths, seeds, and checksums. Rerunning the cloning protocol generates new samples, not the exact waveforms scored here; the published metrics can be recomputed from the released trial scores. Pretrained CMs and ASV systems are available from their original sources. We release weights for four CMs that we trained. We do not redistribute the XLS-R+SLS back-end code or weights because its repository contains no license file.

\section*{Acknowledgment}
During the preparation of this work, the authors used Claude (Anthropic) to assist in TEX editing, in plotting code, and in preparing the figures. The authors wrote, reviewed, and edited all the content and assume full responsibility for it.

\bibliographystyle{IEEEtran}
\bibliography{references}

\begin{thebibliography}{10}
\providecommand{\url}[1]{#1}
\csname url@samestyle\endcsname
\providecommand{\newblock}{\relax}
\providecommand{\bibinfo}[2]{#2}
\providecommand{\BIBentrySTDinterwordspacing}{\spaceskip=0pt\relax}
\providecommand{\BIBentryALTinterwordstretchfactor}{4}
\providecommand{\BIBentryALTinterwordspacing}{\spaceskip=\fontdimen2\font plus
\BIBentryALTinterwordstretchfactor\fontdimen3\font minus
  \fontdimen4\font\relax}
\providecommand{\BIBforeignlanguage}[2]{{%
\expandafter\ifx\csname l@#1\endcsname\relax
\typeout{** WARNING: IEEEtran.bst: No hyphenation pattern has been}%
\typeout{** loaded for the language `#1'. Using the pattern for}%
\typeout{** the default language instead.}%
\else
\language=\csname l@#1\endcsname
\fi
#2}}
\providecommand{\BIBdecl}{\relax}
\BIBdecl

\bibitem{elevenlabs}
\BIBentryALTinterwordspacing
{ElevenLabs}, ``{ElevenLabs}: Instant voice cloning,'' 2025, accessed:
  10.11.2025. [Online]. Available: \url{https://elevenlabs.io}
\BIBentrySTDinterwordspacing

\bibitem{casanova2024xtts}
E.~Casanova, K.~Davis, E.~G{\"o}lge, G.~G{\"o}knar, I.~Gulea, L.~Hart,
  A.~Aljafari, J.~Meyer, R.~Morais, S.~Olayemi, and J.~Weber, ``{XTTS}: a
  massively multilingual zero-shot text-to-speech model,'' in \emph{Proc.
  Interspeech}, 2024, pp. 4978--4982.

\bibitem{hu2026qwen3tts}
H.~Hu, X.~Zhu, T.~He, D.~Guo, B.~Zhang, X.~Wang \emph{et~al.}, ``{Qwen3-TTS}
  technical report,'' arXiv preprint arXiv:2601.15621, 2026.

\bibitem{wu2015spoofing}
Z.~Wu, N.~Evans, T.~Kinnunen, J.~Yamagishi, F.~Alegre, and H.~Li, ``Spoofing
  and countermeasures for speaker verification: A survey,'' \emph{Speech
  Communication}, vol.~66, pp. 130--153, 2015.

\bibitem{kinnunen2020tdcf}
T.~Kinnunen, H.~Delgado, N.~Evans, K.~A. Lee, V.~Vestman, A.~Nautsch
  \emph{et~al.}, ``Tandem assessment of spoofing countermeasures and automatic
  speaker verification: Fundamentals,'' \emph{IEEE/ACM Trans. Audio, Speech,
  Lang. Process.}, vol.~28, pp. 2195--2210, 2020.

\bibitem{wang2020asvspoof2019}
X.~Wang, J.~Yamagishi, M.~Todisco, H.~Delgado, A.~Nautsch, N.~Evans,
  M.~Sahidullah, V.~Vestman, T.~Kinnunen, K.~A. Lee \emph{et~al.}, ``{ASVspoof}
  2019: A large-scale public database of synthesized, converted and replayed
  speech,'' \emph{Comput. Speech Lang.}, vol.~64, p. 101114, 2020.

\bibitem{todisco2019asvspoof}
M.~Todisco, X.~Wang, V.~Vestman, M.~Sahidullah, H.~Delgado, A.~Nautsch
  \emph{et~al.}, ``{ASVspoof} 2019: Future horizons in spoofed and fake audio
  detection,'' in \emph{Proc. Interspeech}, 2019, pp. 1008--1012.

\bibitem{wang2024asvspoof5}
X.~Wang, H.~Delgado, H.~Tak, J.-w. Jung, H.-j. Shim, M.~Todisco \emph{et~al.},
  ``{ASVspoof} 5: Crowdsourced speech data, deepfakes, and adversarial attacks
  at scale,'' in \emph{Proc. ASVspoof 2024 Workshop}, 2024, pp. 1--8.

\bibitem{wang2026asvspoof5db}
------, ``{ASVspoof} 5: Design, collection and validation of resources for
  spoofing, deepfake, and adversarial attack detection using crowdsourced
  speech,'' \emph{Computer Speech \& Language}, vol.~95, p. 101825, 2026.

\bibitem{dowerah2026arena}
S.~Dowerah, A.~Kulkarni, A.~Kulkarni, H.~M. Tran, J.~Kalda, A.~Fedorchenko,
  B.~Fauve, D.~Lolive, T.~Alum{\"a}e, and M.~Magimai-Doss, ``Speech {DF}
  {Arena}: A leaderboard for speech {DeepFake} detection models,'' \emph{IEEE
  Open J. Signal Process.}, vol.~7, pp. 73--81, 2026.

\bibitem{zhang2021silence}
Y.~Zhang, W.~Wang, and P.~Zhang, ``The effect of silence and dual-band fusion
  in anti-spoofing system,'' in \emph{Proc. Interspeech}, 2021, pp. 4279--4283.

\bibitem{muller2021silence}
N.~M{\"u}ller, F.~Dieckmann, P.~Czempin, R.~Canals, K.~B{\"o}ttinger, and
  J.~Williams, ``Speech is silver, silence is golden: What do
  {ASVspoof}-trained models really learn?'' in \emph{Proc. ASVspoof 2021
  Workshop}, 2021, pp. 55--60.

\bibitem{zhang2023silence}
Y.~Zhang, Z.~Li, J.~Lu, H.~Hua, W.~Wang, and P.~Zhang, ``The impact of silence
  on speech anti-spoofing,'' \emph{IEEE/ACM Trans. Audio, Speech, Lang.
  Process.}, vol.~31, pp. 3374--3389, 2023.

\bibitem{liu2023asvspoof2021}
X.~Liu, X.~Wang, M.~Sahidullah, J.~Patino, H.~Delgado, T.~Kinnunen, M.~Todisco,
  J.~Yamagishi, N.~Evans, A.~Nautsch, and K.~A. Lee, ``{ASVspoof} 2021: Towards
  spoofed and deepfake speech detection in the wild,'' \emph{IEEE/ACM Trans.
  Audio, Speech, Lang. Process.}, vol.~31, pp. 2507--2522, 2023.

\bibitem{rubio2026intervention}
S.~Rubio, P.~Bello, D.~Ribas, A.~Miguel, E.~Lleida, and A.~Ortega, ``An
  intervention-based framework for shortcut diagnosis in spoofing
  countermeasures,'' in \emph{Proc. Speaker and Language Recognition Workshop
  (Odyssey)}, 2026, pp. 1--8.

\bibitem{sahidullah2026shortcut}
M.~Sahidullah, H.-j. Shim, R.~G. Hautam{\"a}ki, and T.~H. Kinnunen, ``Shortcut
  learning in binary classifier black boxes: Applications to voice
  anti-spoofing and biometrics,'' \emph{IEEE J. Sel. Topics Signal Process.},
  vol.~19, no.~7, pp. 1542--1557, 2025.

\bibitem{shim2023coinflip}
H.-j. Shim, R.~G. Hautam{\"a}ki, M.~Sahidullah, and T.~Kinnunen, ``How to
  construct perfect and worse-than-coin-flip spoofing countermeasures: A word
  of warning on shortcut learning,'' in \emph{Proc. Interspeech}, 2023, pp.
  785--789.

\bibitem{muller2026watermark}
N.~M. M{\"u}ller and P.~Debus, ``The watermark shortcut: How provenance marking
  sabotages audio deepfake detection,'' \emph{IEEE Signal Process. Lett.},
  vol.~33, pp. 3476--3480, 2026.

\bibitem{partila2026dataset}
M.~Pytlik and P.~Partila, ``{ComTech CloneEval}: a controlled protocol for
  evaluating spoofing countermeasures on cloned voices,'' Zenodo, 2026, doi:
  10.5281/zenodo.24539652.

\bibitem{partila2026clones}
\BIBentryALTinterwordspacing
------, ``{CloneEval-VSB}: recordings of four speakers and their voice clones
  in six controlled conditions,'' Hugging Face, 2026. [Online]. Available:
  \url{https://huggingface.co/datasets/VSB-ComTech/CloneEval-VSB}
\BIBentrySTDinterwordspacing

\bibitem{casanova2022yourtts}
E.~Casanova, J.~Weber, C.~D. Shulby, A.~Candido~Junior, E.~G{\"o}lge, and M.~A.
  Ponti, ``{YourTTS}: Towards zero-shot multi-speaker {TTS} and zero-shot voice
  conversion for everyone,'' in \emph{Proc. 39th Int. Conf. Mach. Learn.
  (ICML), PMLR vol. 162}, 2022, pp. 2709--2720.

\bibitem{wang2023valle}
S.~Chen, C.~Wang, Y.~Wu, Z.~Zhang, L.~Zhou, S.~Liu \emph{et~al.}, ``Neural
  codec language models are zero-shot text to speech synthesizers,'' \emph{IEEE
  Trans. Audio, Speech, Lang. Process.}, vol.~33, pp. 705--718, 2025.

\bibitem{wenger2021hello}
E.~Wenger, M.~Bronckers, C.~Cianfarani, J.~Cryan, A.~Sha, H.~Zheng, and B.~Y.
  Zhao, ````{Hello}, it's me'': Deep learning-based speech synthesis attacks in
  the real world,'' in \emph{Proc. ACM SIGSAC Conf. Computer and Communications
  Security (CCS)}, 2021.

\bibitem{kassis2023breaking}
A.~Kassis and U.~Hengartner, ``Breaking security-critical voice
  authentication,'' in \emph{Proc. IEEE Symp. Security and Privacy (SP)}, 2023,
  pp. 951--968.

\bibitem{kinnunen2018tdcf}
T.~Kinnunen, K.~A. Lee, H.~Delgado, N.~Evans, M.~Todisco, M.~Sahidullah,
  J.~Yamagishi, and D.~A. Reynolds, ``t-{DCF}: a detection cost function for
  the tandem assessment of spoofing countermeasures and automatic speaker
  verification,'' in \emph{Proc. Speaker and Language Recognition Workshop
  (Odyssey)}, 2018, pp. 312--319.

\bibitem{shim2024adcf}
H.-j. Shim, J.-w. Jung, T.~Kinnunen, N.~Evans, J.-F. Bonastre, and I.~Lapidot,
  ``a-{DCF}: an architecture agnostic metric with application to
  spoofing-robust speaker verification,'' in \emph{Proc. Speaker and Language
  Recognition Workshop (Odyssey)}, 2024, pp. 158--164.

\bibitem{reynolds2000gmm}
D.~A. Reynolds, T.~F. Quatieri, and R.~B. Dunn, ``Speaker verification using
  adapted {Gaussian} mixture models,'' \emph{Digit. Signal Process.}, vol.~10,
  no. 1--3, pp. 19--41, 2000.

\bibitem{dehak2011ivector}
N.~Dehak, P.~J. Kenny, R.~Dehak, P.~Dumouchel, and P.~Ouellet, ``Front-end
  factor analysis for speaker verification,'' \emph{IEEE Trans. Audio, Speech,
  Lang. Process.}, vol.~19, no.~4, pp. 788--798, 2011.

\bibitem{snyder2018xvector}
D.~Snyder, D.~Garcia-Romero, G.~Sell, D.~Povey, and S.~Khudanpur, ``X-vectors:
  Robust {DNN} embeddings for speaker recognition,'' in \emph{Proc. IEEE Int.
  Conf. Acoust., Speech, Signal Process. (ICASSP)}, 2018, pp. 5329--5333.

\bibitem{desplanques2020ecapa}
B.~Desplanques, J.~Thienpondt, and K.~Demuynck, ``{ECAPA-TDNN}: Emphasized
  channel attention, propagation and aggregation in {TDNN} based speaker
  verification,'' in \emph{Proc. Interspeech}, 2020, pp. 3830--3834.

\bibitem{nagrani2017voxceleb}
A.~Nagrani, J.~S. Chung, and A.~Zisserman, ``{VoxCeleb}: A large-scale speaker
  identification dataset,'' in \emph{Proc. Interspeech}, 2017, pp. 2616--2620.

\bibitem{nautsch2021asvspoof}
A.~Nautsch, X.~Wang, N.~Evans, T.~H. Kinnunen, V.~Vestman, M.~Todisco
  \emph{et~al.}, ``{ASVspoof} 2019: Spoofing countermeasures for the detection
  of synthesized, converted and replayed speech,'' \emph{IEEE Trans.
  Biometrics, Behavior, and Identity Science}, vol.~3, no.~2, pp. 252--265,
  2021.

\bibitem{yamagishi2021asvspoof}
J.~Yamagishi, X.~Wang, M.~Todisco, M.~Sahidullah, J.~Patino, A.~Nautsch
  \emph{et~al.}, ``{ASVspoof} 2021: accelerating progress in spoofed and
  deepfake speech detection,'' in \emph{Proc. ASVspoof 2021 Workshop}, 2021,
  pp. 47--54.

\bibitem{tak2021rawnet2}
H.~Tak, J.~Patino, M.~Todisco, A.~Nautsch, N.~Evans, and A.~Larcher,
  ``End-to-end anti-spoofing with {RawNet2},'' in \emph{Proc. IEEE Int. Conf.
  Acoust., Speech, Signal Process. (ICASSP)}, 2021, pp. 6369--6373.

\bibitem{tak2021rawgat}
H.~Tak, J.-w. Jung, J.~Patino, M.~Todisco, and N.~Evans, ``Graph attention
  networks for anti-spoofing,'' in \emph{Proc. Interspeech}, 2021, pp.
  2356--2360.

\bibitem{jung2022aasist}
J.-w. Jung, H.-S. Heo, H.~Tak, H.-j. Shim, J.~S. Chung, B.-J. Lee, H.-J. Yu,
  and N.~Evans, ``{AASIST}: Audio anti-spoofing using integrated
  spectro-temporal graph attention networks,'' in \emph{Proc. IEEE Int. Conf.
  Acoust., Speech, Signal Process. (ICASSP)}, 2022, pp. 6367--6371.

\bibitem{muller2022generalize}
N.~M. M{\"u}ller, P.~Czempin, F.~Dieckmann, A.~Froghyar, and K.~B{\"o}ttinger,
  ``Does audio deepfake detection generalize?'' in \emph{Proc. Interspeech},
  2022, pp. 2783--2787.

\bibitem{tak2022wav2vec}
H.~Tak, M.~Todisco, X.~Wang, J.-w. Jung, J.~Yamagishi, and N.~Evans,
  ``Automatic speaker verification spoofing and deepfake detection using
  wav2vec 2.0 and data augmentation,'' in \emph{Proc. Speaker and Language
  Recognition Workshop (Odyssey)}, 2022, pp. 112--119.

\bibitem{wang2022selfsupervised}
X.~Wang and J.~Yamagishi, ``Investigating self-supervised front ends for speech
  spoofing countermeasures,'' in \emph{Proc. Speaker and Language Recognition
  Workshop (Odyssey)}, 2022, pp. 100--106.

\bibitem{zhang2024sls}
Q.~Zhang, S.~Wen, and T.~Hu, ``Audio deepfake detection with self-supervised
  {XLS-R} and {SLS} classifier,'' in \emph{Proc. 32nd ACM Int. Conf.
  Multimedia}, 2024, pp. 6765--6773.

\bibitem{kulkarni2024generalization}
A.~Kulkarni, H.~M. Tran, A.~Kulkarni, S.~Dowerah, D.~Lolive, and
  M.~Magimai.-Doss, ``Exploring generalization to unseen audio data for
  spoofing: insights from {SSL} models,'' in \emph{Proc. ASVspoof 2024
  Workshop}, 2024, pp. 86--93.

\bibitem{ge2025antideepfake}
W.~Ge, X.~Wang, X.~Liu, and J.~Yamagishi, ``Post-training for deepfake speech
  detection,'' in \emph{Proc. IEEE Automatic Speech Recognition and
  Understanding Workshop (ASRU)}, 2025.

\bibitem{huang2025datacentric}
W.~Huang, Y.~Mao, and Y.~Qian, ``A data-centric approach to generalizable
  speech deepfake detection,'' in \emph{Proc. Annu. Meeting Assoc. Comput.
  Linguistics (ACL)}, 2026, \url{https://aclanthology.org/2026.acl-long.796}.

\bibitem{muller2024mlaad}
N.~M. M{\"u}ller, P.~Kawa, W.~H. Choong, E.~Casanova, E.~G{\"o}lge,
  T.~M{\"u}ller, P.~Syga, P.~Sperl, and K.~B{\"o}ttinger, ``{MLAAD}: The
  multi-language audio anti-spoofing dataset,'' in \emph{Proc. Int. Joint Conf.
  Neural Netw. (IJCNN)}, 2024.

\bibitem{otroshi2025foundation}
H.~Otroshi~Shahreza and S.~Marcel, ``Foundation models and biometrics: A survey
  and outlook,'' \emph{IEEE Trans. Inf. Forensics Security}, vol.~20, pp.
  9113--9138, 2025.

\bibitem{dao2026comparison}
A.-T. Dao, D.~Matrouf, M.~Rouvier, and N.~Evans, ``A comparison of {SSL}-based
  feature extractors and back-end classifiers for spoofing detection: A
  multi-corpus training and cross-linguistic analysis,'' in \emph{Proc. Speaker
  and Language Recognition Workshop (Odyssey)}, 2026, pp. 263--268.

\bibitem{wang2026asvspoof5eval}
X.~Wang, H.~Delgado, N.~Evans, X.~Liu, T.~Kinnunen, H.~Tak \emph{et~al.},
  ``{ASVspoof} 5: Evaluation of spoofing, deepfake, and adversarial attack
  detection using crowdsourced speech,'' \emph{IEEE Trans. Audio, Speech, Lang.
  Process.}, vol.~34, pp. 2354--2367, 2026.

\bibitem{pratap2020mls}
V.~Pratap, Q.~Xu, A.~Sriram, G.~Synnaeve, and R.~Collobert, ``{MLS}: A
  large-scale multilingual dataset for speech research,'' in \emph{Proc.
  Interspeech}, 2020, pp. 2757--2761.

\bibitem{sharma2026voxenes}
A.~Sharma and G.~Wang, ``{VoxENES} 2026: Benchmarking generalization of speech
  spoofing detectors against {LLM}-era {TTS} and voice conversion,'' in
  \emph{Proc. Interspeech}, 2026, pp. 7405--7409.

\bibitem{wang2026vived}
W.~Wang, X.~Zi, M.~Prasad, J.~Lipman, and S.~K. Jha, ``Beyond known speakers:
  Enhancing spoofing detection generalization with {VIVED},'' in \emph{Proc.
  2nd ACM Workshop Deepfake, Deception, Disinformation Security}, 2026, pp.
  34--41.

\bibitem{borodin2026travel}
K.~Borodin, V.~Kudryavtsev, M.~Maslov, M.~Gorodnichev, and G.~Mkrtchian, ``When
  spoof detectors travel: Evaluation across 66 languages in the low-resource
  language spoofing corpus,'' in \emph{Proc. Interspeech}, 2026, pp. 782--787.

\bibitem{rosello2023conformer}
E.~Rosell{\'o}, A.~Gomez-Alanis, A.~M. Gomez, and A.~M. Peinado, ``A
  conformer-based classifier for variable-length utterance processing in
  anti-spoofing,'' in \emph{Proc. Interspeech}, 2023, pp. 5281--5285.

\bibitem{geirhos2020shortcut}
R.~Geirhos, J.-H. Jacobsen, C.~Michaelis, R.~Zemel, W.~Brendel, M.~Bethge, and
  F.~A. Wichmann, ``Shortcut learning in deep neural networks,'' \emph{Nature
  Machine Intelligence}, vol.~2, no.~11, pp. 665--673, 2020.

\bibitem{chettri2020artefacts}
B.~Chettri, E.~Benetos, and B.~L.~T. Sturm, ``Dataset artefacts in
  anti-spoofing systems: A case study on the {ASVspoof} 2017 benchmark,''
  \emph{IEEE/ACM Trans. Audio, Speech, Lang. Process.}, vol.~28, pp.
  3018--3028, 2020.

\bibitem{sassd2024}
L.~Wang, L.~Yu, Y.~Zhang, and H.~Xie, ``Generalizable speech spoofing detection
  against silence trimming with data augmentation and multi-task
  meta-learning,'' \emph{IEEE/ACM Trans. Audio, Speech, Lang. Process.},
  vol.~32, pp. 3296--3310, 2024.

\bibitem{stanek2026hear}
V.~Stan{\v e}k, V.~Jirmusov{\'a}, A.~Firc, K.~Malinka, J.~Re{\v s}, and
  M.~Pere{\v s}{\'\i}ni, ``What do deepfake speech detectors actually hear?''
  in \emph{Proc. Interspeech}, 2026, pp. 5981--5986.

\bibitem{pirker2011ptdb}
G.~Pirker, M.~Wohlmayr, S.~Petrik, and F.~Pernkopf, ``A pitch tracking corpus
  with evaluation on multipitch tracking scenario,'' in \emph{Proc.
  Interspeech}, 2011, pp. 1509--1512.

\bibitem{radford2023whisper}
A.~Radford, J.~W. Kim, T.~Xu, G.~Brockman, C.~McLeavey, and I.~Sutskever,
  ``Robust speech recognition via large-scale weak supervision,'' in
  \emph{Proc. Int. Conf. Mach. Learn. (ICML)}, 2023, pp. 28\,492--28\,518.

\bibitem{silero_vad}
{Silero Team}, ``Silero {VAD}: pre-trained enterprise-grade voice activity
  detector, version 6.2.3,'' GitHub repository. [Online]. Available:
  \url{https://github.com/snakers4/silero-vad}, 2025, accessed: Nov. 19, 2026.

\bibitem{babu2022xlsr}
A.~Babu, C.~Wang, A.~Tjandra, K.~Lakhotia, Q.~Xu, N.~Goyal \emph{et~al.},
  ``{XLS-R}: Self-supervised cross-lingual speech representation learning at
  scale,'' in \emph{Proc. Interspeech}, 2022, pp. 2278--2282.

\bibitem{tak2022rawboost}
H.~Tak, M.~Kamble, J.~Patino, M.~Todisco, and N.~Evans, ``{RawBoost}: A raw
  data boosting and augmentation method applied to automatic speaker
  verification anti-spoofing,'' in \emph{Proc. IEEE Int. Conf. Acoust., Speech
  Signal Process. (ICASSP)}, 2022, pp. 6382--6386.

\bibitem{pratap2023mms}
V.~Pratap, A.~Tjandra, B.~Shi, P.~Tomasello, A.~Babu, S.~Kundu \emph{et~al.},
  ``Scaling speech technology to 1,000+ languages,'' \emph{J. Mach. Learn.
  Res.}, vol.~25, 2024.

\bibitem{nii_antideepfake_hf}
{NII Yamagishi Lab}, ``{xls-r-2b-anti-deepfake-nda}: model card,'' Hugging
  Face. [Online]. Available:
  \url{https://huggingface.co/nii-yamagishilab/xls-r-2b-anti-deepfake-nda},
  2025, accessed: Nov. 19, 2026.

\bibitem{ravanelli2021speechbrain}
M.~Ravanelli, T.~Parcollet, P.~Plantinga, A.~Rouhe, S.~Cornell, L.~Lugosch,
  C.~Subakan, N.~Dawalatabad, A.~Heba, J.~Zhong \emph{et~al.}, ``{SpeechBrain}:
  A general-purpose speech toolkit,'' arXiv preprint arXiv:2106.04624, 2021.

\bibitem{sb_ecapa_card}
{SpeechBrain}, ``Model card: speechbrain/spkrec-ecapa-voxceleb,''
  \url{https://huggingface.co/speechbrain/spkrec-ecapa-voxceleb}, accessed:
  Nov. 20, 2026.

\bibitem{sb_xvect_card}
------, ``Model card: speechbrain/spkrec-xvect-voxceleb,''
  \url{https://huggingface.co/speechbrain/spkrec-xvect-voxceleb}, accessed:
  Nov. 20, 2026.

\bibitem{brummer2006application}
N.~Br{\"u}mmer and J.~du~Preez, ``Application-independent evaluation of speaker
  detection,'' \emph{Computer Speech \& Language}, vol.~20, no. 2--3, pp.
  230--275, 2006.

\bibitem{vanleeuwen2007introduction}
D.~A. van Leeuwen and N.~Br{\"u}mmer, ``An introduction to
  application-independent evaluation of speaker recognition systems,'' in
  \emph{Speaker Classification I}.\hskip 1em plus 0.5em minus 0.4em\relax
  Springer, 2007, pp. 330--353.

\bibitem{efron1993bootstrap}
B.~Efron and R.~J. Tibshirani, \emph{An Introduction to the Bootstrap}.\hskip
  1em plus 0.5em minus 0.4em\relax Chapman \& Hall/CRC, 1993.

\bibitem{bolle2004subsets}
R.~M. Bolle, N.~K. Ratha, and S.~Pankanti, ``Error analysis of pattern
  recognition systems---the subsets bootstrap,'' \emph{Computer Vision and
  Image Understanding}, vol.~93, no.~1, pp. 1--33, 2004.

\end{thebibliography}

\end{document}